\documentclass[10pt,twocolumn,letterpaper]{article}
\usepackage{cvpr}           

\definecolor{cvprblue}{rgb}{0.21,0.49,0.74}
\usepackage[breaklinks,colorlinks,allcolors=cvprblue]{hyperref}
\hypersetup{pdftitle={RadoGen: Clinically Rewarded Radiology Report Generation with Cross-Model Uncertainty Checking},pdfauthor={Cody Chen},pdfsubject={Radiology report generation with cross-model uncertainty checking},pdfkeywords={chest X-ray, report generation, self-critical sequence training, RadCliQ, cross-model verification}}

\def\paperID{}
\def\confName{CVPR}
\def\confYear{2025}

\title{RadoGen: Clinically Rewarded Radiology Report Generation with Cross-Model Uncertainty Checking}

\author{Cody Chen\\
UC Berkeley$^{\ast}$
}

\begin{document}
\raggedbottom
\maketitle

\begingroup
\let\thefootnote\relax
\footnotetext{$^{\ast}$This work was conducted independently during the author's high school studies; the author is currently an undergraduate at UC Berkeley.}
\endgroup

\begin{abstract}
%%%%%%%%% ABSTRACT %%%%%%%%%
High study volumes and unavoidable reader error constrain chest radiograph reporting. Report generators and image classifiers are usually developed and evaluated separately, so a generated report's condition-level assertions and a detector's probabilities are seldom compared, and disagreements can go unnoticed. RadoGen surfaces these cross-model disagreements as an explicit review signal. A report generator is fine-tuned with self-critical sequence training against RadCliQ-v1, a clinical composite fitted to radiologist error counts, while a published metadata-aware detector reads the same radiograph alongside patient demographics. A per-condition cross-check gate reconciles the two outputs, passing agreement through, deferring to the detector when the report is silent, and routing contradictions as \emph{Uncertain} for review. On a 72-report CheXpert Plus validation subset, fine-tuning raises RaTEScore, an entity-aware metric not used in training, by 2.00\%, while BERTScore, CheXbert similarity, and RadGraph F1 decline and BLEU-2 is unchanged. On 234 validation images, cross-checking lowers the issued-call error rate from 19.1\% (detector-only) and 22.8\% (report-only) to 18.3\% (201 wrong of 1,101 issued calls; 94.1\% coverage) by routing 69 of 1,170 calls to review, withholding 22 wrong and 47 correct detector calls.
\end{abstract}

\vspace{2mm}
\noindent{\small\textbf{Keywords:} chest X-ray, report generation, self-critical sequence training, RadCliQ, cross-model verification}

\section{Introduction}
\label{sec:intro}
%%%%%%%%% INTRODUCTION %%%%%%%%%
Growing imaging volumes place sustained workload pressure on radiologists, and every study carries a nonzero risk of missed or misread findings: day-to-day discrepancy rates are estimated at 3--5\% of reported studies \cite{brady2017error}. Across all care settings in the United States, diagnostic errors cause an estimated 795{,}000 deaths or permanent disabilities each year \cite{newmantoker2024burden}. Chest radiography, one of the most frequently performed imaging exams, is a natural setting for assistance because findings can be subtle and overlapping.

Automated detection and report generation have largely been developed and evaluated separately. On the detection side, CheXNet exceeded the average F1 of four radiologists for pneumonia detection on a 420-image test set from the frontal view alone \cite{rajpurkar2017chexnet}. CheXpert scaled classification to 224{,}316 radiographs across 14 multi-label observations with an explicit uncertain class \cite{irvin2019chexpert}, and CheXpert Plus added paired free-text reports, patient demographics, and de-identified DICOMs alongside a findings-section encoder--decoder baseline \cite{chambon2024chexpertplus}. On the generation side, Chen et al.\ introduced a memory-driven Transformer encoder--decoder for report writing \cite{chen2020r2gen}; however, fluency alone does not guarantee diagnostic accuracy, motivating evaluation on clinical correctness alongside language metrics \cite{liu2019clinicallyaccurate}. Delbrouck et al.\ further showed that semantic rewards derived from clinical entities and relations, optimized via reinforcement learning, can improve factual correctness \cite{delbrouck2022semanticrewards}.

Implementing these clinical rewards and evaluations relies on automated extraction and scoring tools. RadGraph and its extension RadGraph-XL extract clinical entities and relations from reports \cite{jain2021radgraph,delbrouck2024radgraphxl}, CheXbert produces BERT-based report labels \cite{smit2020chexbert}, and RadCliQ combines CheXbert embedding similarity with lexical, contextual, and graph metrics into a composite fitted to radiologist-judged error counts \cite{yu2023radcliq}. To our knowledge, few systems compare a generator's per-condition assertions with an independent detector's predictions after generation and surface their disagreements for review, leaving radiologists without a direct indicator of when the two conflict.

We present RadoGen, a dual-reader assistance system designed for frontal chest radiographs that combines a clinically rewarded report generator with MetaCheX, our previously published metadata-aware detector \cite{he2025metachex}, and flags per-condition disagreements for human review. Our contributions are: (i)~self-critical sequence training (SCST) of a CheXpert Plus findings generator using negated RadCliQ-v1 as the reward; (ii)~integration of a separately trained, demographics-aware detector reading the same radiograph; and (iii)~a rule-based cross-check gate that reconciles entity states with detector probabilities and evaluates the resulting abstention trade-off on CheXpert Plus validation data.
%%%%%%%%% INTRODUCTION %%%%%%%%%
\section{Method}
\label{sec:method}
%%%%%%%%% METHOD %%%%%%%%%

\subsection{System overview}
\label{sec:method_overview}
\begin{figure*}[t]
  \centering
  \includegraphics[width=0.92\linewidth]{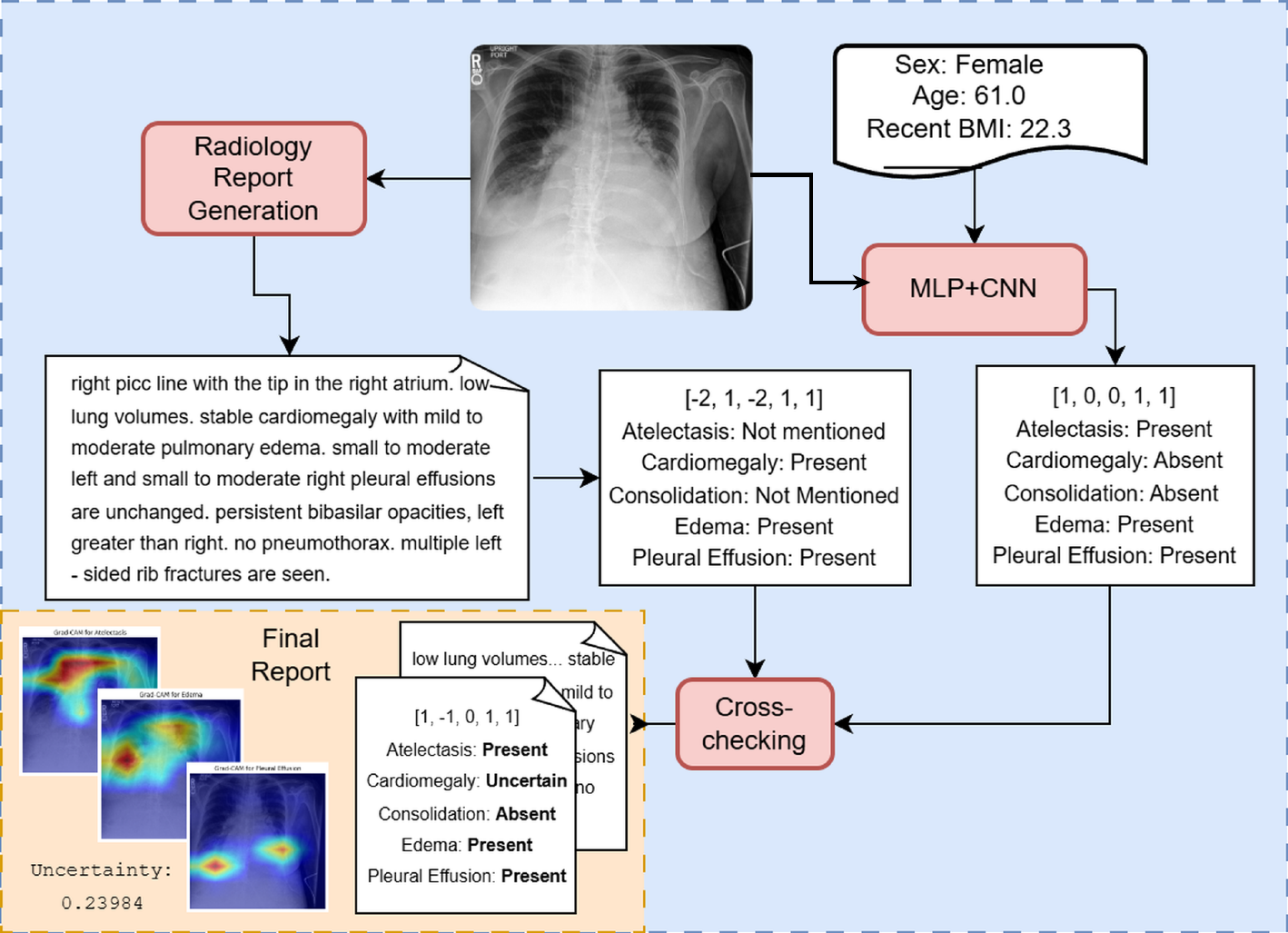}
  \caption{End-to-end overview on a worked example. Vectors are ordered [atelectasis, cardiomegaly, consolidation, edema, pleural effusion]. The generated report reduces to $[-2,1,-2,1,1]$ and MetaCheX predicts $[1,0,0,1,1]$; cross-checking yields $[1,-1,0,1,1]$, marking the cardiomegaly contradiction \emph{Uncertain}. Grad-CAM maps are shown for atelectasis, edema, and pleural effusion; the displayed uncertainty is 0.23984.}
  \label{fig:system_overview}
\end{figure*}

RadoGen takes a chest radiograph and, when available, the patient's age, sex, and recent BMI, routing the study to both readers in parallel (\cref{fig:system_overview}). The report generator produces a findings section, from which RadGraph-XL extracts clinical entities and maps them to a presence state for each of five conditions: atelectasis, cardiomegaly, consolidation, edema, and pleural effusion. In parallel, MetaCheX fuses the image with patient metadata and outputs a probability for each condition. A cross-check gate then reconciles the extracted text states with the detector predictions per condition.

For review, the radiologist receives the generated findings report alongside per-condition statuses (\emph{Present}, \emph{Absent}, or \emph{Uncertain}), a detector-side Monte Carlo dropout uncertainty score, and Grad-CAM maps highlighting image regions driving positive detector scores.

\subsection{Clinically rewarded report generation}
\label{sec:method_generator}
The report generator is a vision encoder--decoder transformer fine-tuned from the released CheXpert Plus findings baseline checkpoint \texttt{IAMJB/\allowbreak chexpert-\allowbreak mimic-\allowbreak cxr-\allowbreak findings-\allowbreak baseline} \cite{chambon2024chexpertplus}, which was pretrained on MIMIC-CXR and CheXpert Plus. The encoder is a SwinV2-Tiny vision transformer \cite{liu2022swinv2} (embedding dimension 96; stage widths 96/192/384/768; depths $[2,2,6,2]$; heads $[3,6,12,24]$; $4\times4$ patches). The decoder is a two-layer BERT-style text decoder with cross-attention, hidden width 768, 16 heads, a 4{,}096-wide feed-forward block, and a 14{,}662-wordpiece vocabulary. The model has 61.3M trainable parameters and processes images resized to $224\times224$ with ImageNet normalization.

\begin{figure}[t]
  \centering
  \includegraphics[width=\columnwidth]{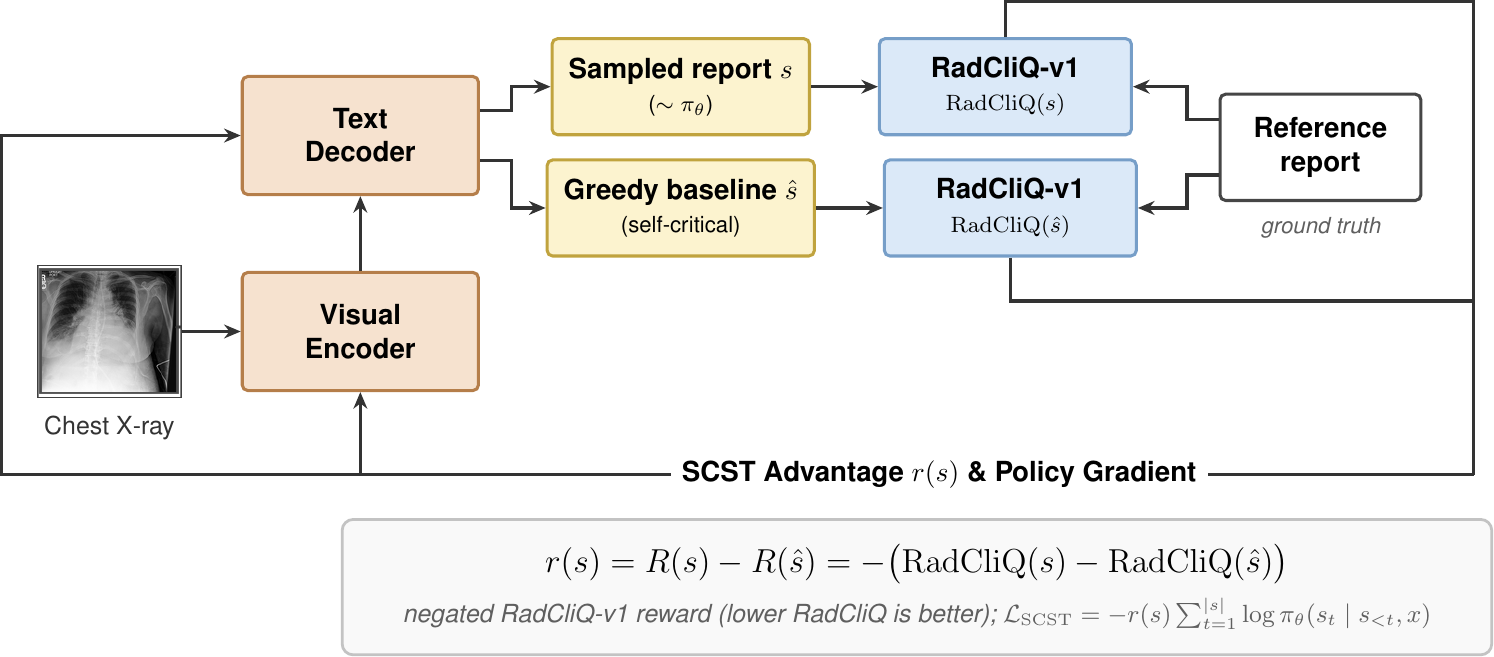}
  \caption{The SCST fine-tuning loop. Sampled ($s$) and greedy baseline ($\hat{s}$) reports are scored against the reference findings by RadCliQ-v1; the negated reward difference $r(s)=R(s)-R(\hat{s})$ drives the policy-gradient update.}
  \label{fig:scst_loop}
\end{figure}

Rather than optimizing per-token likelihood, fine-tuning optimizes RadCliQ-v1, a composite calibrated to radiologist error counts. Cross-entropy is a per-token objective that rewards surface fluency and can assign similar likelihood to ``no pneumothorax'' and ``small pneumothorax'' despite their opposite clinical meanings. We therefore fine-tune with self-critical sequence training (SCST) \cite{rennie2017scst}. A report $s$ is sampled from the policy $\pi_\theta$, a greedy report $\hat{s}$ is decoded as the self-critical baseline, and the two are compared under the reward $R(s) = -\mathrm{RadCliQ\text{-}v1}(s)$ (negated because lower RadCliQ-v1 is better), giving advantage $r(s)$:
\begin{align}
r(s) &= R(s)-R(\hat{s}), \label{eq:scst_reward}\\
\mathcal{L}_{\mathrm{SCST}} &= -r(s)\sum_{t=1}^{|s|}\log \pi_\theta(s_t\mid s_{<t},x). \label{eq:scst_loss}
\end{align}
Training uses AdamW \cite{loshchilov2019adamw} at a learning rate of $5\times10^{-5}$ with batch size 12 in FP32 (\cref{fig:scst_loop}).

RadCliQ-v1 \cite{yu2023radcliq} is a linear composite of BLEU-2 \cite{papineni2002bleu}, BERTScore \cite{zhang2020bertscore}, CheXbert embedding similarity \cite{yu2023radcliq,smit2020chexbert}, and RadGraph F1 \cite{yu2023radcliq,jain2021radgraph} over standardized component scores, with coefficients fitted to radiologist error counts on MIMIC-CXR impression reports. We apply RadCliQ-v1 to findings sections rather than impression reports, and report the mean per-report reciprocal score ($1/\mathrm{RadCliQ\text{-}v1}$) during evaluation so that higher values indicate better quality. However, because the reciprocal is nonlinear, this mean is sensitive to individual reports with very low RadCliQ-v1.

\subsection{Context-aware disease detection}
\label{sec:method_metachex}
MetaCheX, introduced in our previous work \cite{he2025metachex}, augments a CNN backbone with patient demographics. Age, sex, and recent BMI form a three-dimensional vector that a small MLP maps through $3\rightarrow 12\rightarrow 8$ units; the resulting 8-dimensional metadata embedding is concatenated with the 1{,}536-dimensional pooled image features of the EfficientNet-B3 backbone \cite{tan2019efficientnet}, yielding a 1{,}544-dimensional fused vector that a shared head classifies into the five conditions. On CheXpert Plus, this configuration reaches a mean AUROC of 0.882 \cite{he2025metachex}. At inference, Monte Carlo dropout \cite{gal2016dropout} computes predictive uncertainty across stochastic forward passes of the detector, shown on the review display alongside Grad-CAM maps \cite{selvaraju2020gradcam}; neither enters the cross-check.

\subsection{Cross-checking}
\label{sec:method_crosscheck}
Cross-checking operates on structured entities rather than raw text. RadGraph-XL labels anatomy and observation entities in the generated report as definitely present, uncertain, or definitely absent \cite{delbrouck2024radgraphxl,jain2021radgraph}. We map these entities onto the five conditions by matching each condition's head noun, so that ``small to moderate left pleural effusion'' registers as present for pleural effusion. The result is a state $s_c\in\{-2,-1,0,1\}$ per condition, where $-2$ denotes unmentioned, $-1$ uncertain, $0$ absent, and $1$ present. MetaCheX binarizes its predicted probability $p_c\in\{0,1\}$ at threshold 0.5. The gate $q_c$ reconciles the two:
\begin{equation}
q_c=\begin{cases}
-1 & (s_c,p_c)\in\{(-1,0),(-1,1),(0,1),(1,0)\},\\
 1 & (s_c,p_c)\in\{(-2,1),(1,1)\},\\
 0 & (s_c,p_c)\in\{(-2,0),(0,0)\},
\end{cases}
\label{eq:crosscheck}
\end{equation}
with $q_c=-1$ denoting \emph{Uncertain}, $1$ \emph{Present}, and $0$ \emph{Absent}. Rather than overriding the detector on conflict, the gate routes any disagreement to abstention.

A report's silence is treated as weak evidence because findings sections routinely omit incidental or negative observations; interpreting $-2$ as absence would allow the generator to suppress findings supported by the image.

\Cref{fig:system_overview} illustrates a worked case. For a study with a right-sided PICC line, low lung volumes, and stable cardiomegaly, the generated report yields $s=[-2,1,-2,1,1]$ (atelectasis and consolidation unmentioned; cardiomegaly, edema, and pleural effusion asserted). MetaCheX predicts $p=[1,0,0,1,1]$ (atelectasis present, cardiomegaly absent, consolidation absent, edema and pleural effusion present), and the gate outputs $q=[1,-1,0,1,1]$. Atelectasis is deferred to the detector because the report is silent, consolidation is recorded as absent, and cardiomegaly is flagged as \emph{Uncertain} due to contradiction. The display shows the unedited report, a detector uncertainty of 0.23984, Grad-CAM maps for the conditions the detector predicts present (atelectasis, edema, and pleural effusion), and an Uncertain status on cardiomegaly, the point of disagreement.
%%%%%%%%% METHOD %%%%%%%%%

\section{Experiments}
\label{sec:experiments}
%%%%%%%%% EXPERIMENTS %%%%%%%%%

\subsection{Setup}
\label{sec:exp_setup}
\paragraph{Data.} All experiments use CheXpert Plus \cite{chambon2024chexpertplus}. Report generation is trained on the findings sections of about 51{,}960 images and evaluated on the 72 validation reports with at least two words of findings text, which form a subset of the 234-image CheXpert official validation split \cite{irvin2019chexpert}. Detection and cross-checking are evaluated on all 234 official validation images, which carry binary $0/1$ labels for the five conditions. The detector was trained on 200{,}905 images, and all training and inference ran on a single 12\,GB RTX~4070 GPU.

\paragraph{Metrics.} Report generation is scored by 1/RadCliQ-v1 \cite{yu2023radcliq}, by RaTEScore \cite{zhao2024ratescore} (an entity-aware metric computed for evaluation only), and by the four RadCliQ-v1 components separately. For cross-checking (evaluated using the SCST fine-tuned generator), an issued call is correct when it matches the reference label and wrong when it does not; an \emph{Uncertain} abstention is neither, and coverage is the fraction of calls issued. In the report-only arm, unmentioned conditions ($s_c=-2$) are treated as absent ($0$). An image is counted as having no wrong issued call when none of its issued calls is wrong; for the single-source arms, which never abstain, this corresponds to all five calls correct.

\subsection{Report generation}
\label{sec:exp_generator}
\begin{figure*}[t]
  \centering
  \includegraphics[width=\textwidth]{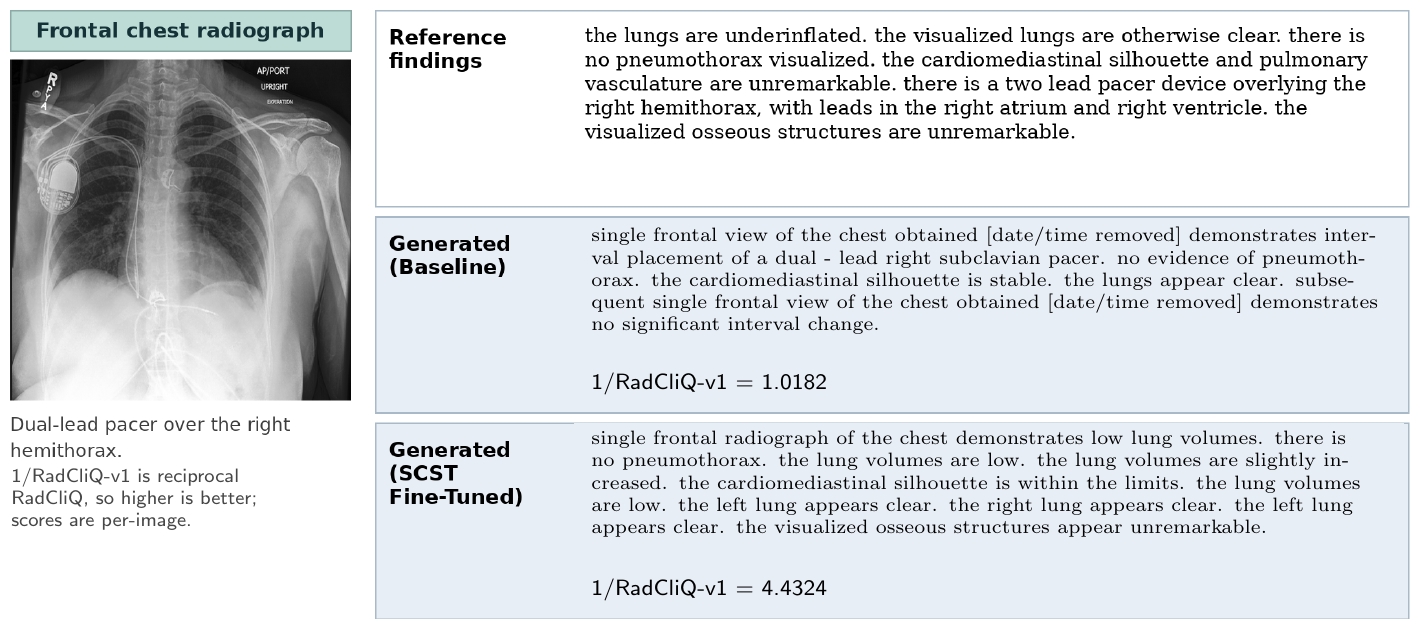}
  \caption{One validation study (identifying details and baseline timestamps removed). Left: radiograph. Right: reference findings, baseline report, and verbatim SCST fine-tuned report, with per-image 1/RadCliQ-v1 of 1.0182 and 4.4324. This study is among the largest per-report gains and is not representative. Chest radiograph and reference findings \textcopyright{} Stanford AIMI, CheXpert Plus (DOI: 10.71718/6nvz-pm34), shown for non-commercial research.}
  \label{fig:qualitative}
\end{figure*}

\Cref{tab:radogen} compares the released baseline with the fine-tuned checkpoint on the same 72 reports. RaTEScore, which was not part of the training reward, rises from 0.501 to 0.511 (+2.00\%). Mean 1/RadCliQ-v1 rises from 1.167 to 1.197 (+2.57\%). However, BERTScore falls by 9.11\%, CheXbert similarity by 4.83\%, and RadGraph F1 by 3.97\%, while BLEU-2 is essentially unchanged (0.15464 to 0.15467; +0.02\%). \Cref{fig:qualitative} shows one such report: per-report 1/RadCliQ-v1 jumps from 1.0182 to 4.4324, yet the fine-tuned output repeats phrases ("the lung volumes are low") and omits the dual-lead pacer, highlighting potential reward-hacking behavior.

\begin{table}[t]
  \centering
  \small
  \setlength{\tabcolsep}{3pt}
  \begin{tabular}{@{}lcccc@{}}
    \toprule
    Metric & Baseline & Fine-tuned & $\Delta$ abs. & $\Delta$ rel. \\
    \midrule
    1/RadCliQ-v1 $\uparrow$ & 1.167 & \textbf{1.197} & +0.030 & +2.57\% \\
    RaTEScore $\uparrow$ & 0.501 & \textbf{0.511} & +0.010 & +2.00\% \\
    BLEU-2 $\uparrow$ & 0.155 & 0.155 & +0.000 & +0.02\% \\
    BERTScore $\uparrow$ & 0.384 & 0.349 & $-0.035$ & $-9.11\%$ \\
    CheXbert similarity $\uparrow$ & 0.414 & 0.394 & $-0.020$ & $-4.83\%$ \\
    RadGraph F1 $\uparrow$ & 0.302 & 0.290 & $-0.012$ & $-3.97\%$ \\
    \bottomrule
  \end{tabular}
  \caption{Report generation on the 72-report CheXpert Plus validation subset. RaTEScore is computed for evaluation only; unrounded BLEU-2 is 0.15464 vs.\ 0.15467. Three RadCliQ-v1 components fall while the composite rises.}
  \label{tab:radogen}
\end{table}

\subsection{Cross-checking}
\label{sec:exp_crosscheck}
We evaluate cross-checking on the 234 validation images across three arms: report-only, detector-only, and the cross-check gate. Withholding calls where the two readers disagree lowers total wrong issued calls from 223 of 1{,}170 (detector-only, 19.1\%) and 267 of 1{,}170 (report-only, 22.8\%) to 201 of 1{,}101 issued calls (18.3\%), while abstaining on 69 calls routed to review (94.1\% coverage). Of those 69 abstentions, 22 caught detector errors and 47 held correct detector calls for confirmation. At the image level, 104 of 234 images (44.4\%) have no wrong issued call under the gate, compared with 88 (37.6\%) for the report-only arm and 96 (41.0\%) for the detector-only arm. \Cref{tab:crosscheck} reports counts and issued-call error rates per condition. Relative to the gate's issued-call error rate, the report-only arm is 13.7 percentage points worse on pleural effusion and 4.8 points worse on edema, while the detector-only arm is 3.5 and 2.2 points worse on the same two conditions. On consolidation, all three arms tie, and on atelectasis the detector-only arm ties the gate. For the detector's own published evaluation, we refer to MetaCheX \cite{he2025metachex}.

\begin{table}[t]
  \centering
  \footnotesize
  \setlength{\tabcolsep}{3pt}
  \resizebox{\columnwidth}{!}{%
  \begin{tabular}{@{}lcccc@{}}
    \toprule
    Condition & Gate wrong (/issued) & Report-only & Detector-only & Abstain \\
    \midrule
    Atelectasis & 71 (30.3\%) & 80 (34.2\%) & 71 (30.3\%) & 0 \\
    Cardiomegaly & 58 (25.0\%) & 65 (27.8\%) & 60 (25.6\%) & 2 \\
    Consolidation & 33 (14.1\%) & 33 (14.1\%) & 33 (14.1\%) & 0 \\
    Edema & 20 (9.3\%) & 33 (14.1\%) & 27 (11.5\%) & 19 \\
    Pleural effusion & 19 (10.2\%) & 56 (23.9\%) & 32 (13.7\%) & 48 \\
    \midrule
    All calls & 201/1{,}101 (18.3\%) & 267/1{,}170 (22.8\%) & 223/1{,}170 (19.1\%) & 69/1{,}170 (5.9\%) \\
    No wrong issued (images) & 104/234 (44.4\%) & 88/234 (37.6\%) & 96/234 (41.0\%) & --- \\
    \bottomrule
  \end{tabular}}
  \caption{Cross-check on the 234 validation images. Gate error percentages are computed over issued calls ($234-\text{Abstain}$ per condition; 1{,}101 overall). Gate abstentions (\emph{Uncertain}, routed to review) are neither correct nor wrong and give 94.1\% coverage.}
  \label{tab:crosscheck}
\end{table}
%%%%%%%%% EXPERIMENTS %%%%%%%%%

\section{Conclusion}
\label{sec:conclusion}
%%%%%%%%% CONCLUSION %%%%%%%%%
RadoGen pairs a clinically rewarded chest radiograph report generator with an independent metadata-aware detector to turn per-condition conflict into an explicit review signal. On CheXpert Plus validation data, SCST fine-tuning against negated RadCliQ-v1 raises RaTEScore (+2.00\%) while BERTScore, CheXbert similarity, and RadGraph F1 decline. Across 234 validation images, cross-checking disagreements lowers erroneous issued condition calls from 223 to 201 across 1{,}101 issued calls at 94.1\% coverage.
%%%%%%%%% CONCLUSION %%%%%%%%%

\section*{Limitations}
This is a retrospective, single-dataset evaluation on five con
ditions and findings sections only, with no radiologist reader
study. The validation set is small (234 images; 72 reports for
generation), so no significance claims are made. RadoGen
is a research prototype and is not for clinical use.

\section*{AI use statement}
Generative AI tools were used to assist with drafting and editing this manuscript from the author's poster, results, and notes, and to audit the text, figures, and references for consistency. They were not used to conduct the experiments or generate the reported results. The author reviewed and verified all AI-assisted content and takes full responsibility for the final manuscript.

\section*{Acknowledgments}
This research used data provided by the Stanford Center for Artificial Intelligence in Medicine and Imaging (AIMI). The CheXpert Plus dataset \cite{chambon2024chexpertplus} is available from Stanford AIMI under its research use agreement (dataset DOI: 10.71718/6nvz-pm34); it is not redistributed here.

{
    \small
    \bibliographystyle{ieeenat_fullname}
    \bibliography{references}
}

\end{document}